\documentclass[12pt]{article}
\usepackage{amsfonts}
\usepackage{hyperref}
\usepackage{amsmath,amssymb}
\usepackage{graphicx}
\usepackage{amsmath,amssymb}
\usepackage{here}
\usepackage{url}
\usepackage{bm}
\usepackage{multirow}

\title{Solving the Schr$\ddot{o}$dinger equation in a two-dimensional space }

\author {Yasushi Muraki ${}^{\text {*)}}$ \\ 
\normalsize *) Institute for Space-Earth Environment, Nagoya University,\\
\normalsize Chikusa, Nagoya, Aichi 464-8601, Japan\\ 
\small email: muraki@isee.nagoya-u.ac.jp\\}

\date{}

\begin{document}

\maketitle

\begin{abstract}
In this paper, we first demonstrate that the excited states composed of
charm or bottom quarks and their antiquarks can be represented, to an
excellent approximation, by straight lines on a semi-logarithmic graph.
Mathematically, if the n-th excited state is denoted by Mass(n) and the
first excited state is given by Mass(1), then 
Mass(n) = $\mathcal{G}$$\cdot$log(n) +
Mass(1). The coefficient is nearly constant at 1858 MeV, regardless
of the quark's flavor. Herein, we discuss why this relationship holds.
The potential energy between a quark and an antiquark is generally
described by a combination of Coulomb-type and string-type potentials
and a logarithmic potential V(r) = $\mathcal{G}$$\cdot$log($r$/$r_{o}$). 
The Coulomb-type potential acts in three-dimensional space, 
while the string-type acts in one dimension; in comparison, 
the logarithmic potential acts in any
number of dimensions. We solve the two-dimensional Schr$\ddot{o}$dinger equation
and suggest that the bound state between $q$ and $\bar{q}$ is realized in two
dimensions by demonstrating that its solution matches the observed
quark--antiquark resonance states.

\end{abstract}


\section*{1. Introduction} 

In this paper, we first present the results of a numerical solution to the 
Schr$\ddot{o}$dinger equation of quantum mechanics to describe motion in a two-dimensional microscopic space. 
It is widely established that motion at the microscopic scale
  is described by the Schr$\ddot{o}$dinger equation. Furthermore, as the world we observe is 
  three-dimensional, the solutions to the Schr$\ddot{o}$dinger equation for a two-dimensional space have not yet been widely studied. Therefore, 
  these solutions are expected to be 
  of great value to future studies.\\ 
  
Herein, we apply the solutions to the two-dimensional Schr$\ddot{o}$dinger equation to 
the resonance states of real elementary particles, particularly those composed 
of quarks and antiquarks and demonstrate that these states can be explained 
by the solutions to the two-dimensional Schr$\ddot{o}$dinger equation. 
Furthermore, 
to understand why the resonance states of elementary particles can be described 
in the form of $\mathcal{G}$log(n) (n=1,2,3,…), we compare them with the behavior 
of electric field lines generated by a dipole electric field. In a three-dimensional space, 
the electric force can be described by the Coulomb force, 
namely, F(r) $\sim$$e^{2}$/$r^{2,}$ and the potential is represented 
by V(r) $\sim$ $e^{2}$/r. 
In comparison, in a two-dimensional space, the Coulomb force is described 
by F(r) $\sim$$e^{2}$/r, and the potential energy is described
 by V(r) $\sim$$e^{2}$ $\cdot$ log($r$/$r_{o}$), 
implying that, at a point located at the same distance (r) from 
the center of a charged particle, the electric field generated 
by a charged particle is stronger in the two-dimensional case. 
 The above reasoning may explain why the interaction is stronger 
 in a two-dimensional space\\
 
The remainder of this paper is organized as follows: In Section 2, we first demonstrate
 that the excited states of mesons composed of quarks and antiquarks are represented 
 by a straight line on a semi-logarithmic graph. In Section 3, to explain these experimental results, we present solutions obtained by numerically 
 solving the two-dimensional and three-dimensional Schr$\ddot{o}$dinger equations. 
 In particular, we calculated the eigenvalues 
 for the two cases where the nodal quantum number is $n_{r}$ = 0 and $n_{r}$ $\neq$ 0. 
 We also present the normalized probability density and the radial density distributions. 
 As an application of these solutions (eigenstates), we adapt them to the resonance 
 states of elementary particles and compare them with experimental data. In Section 4, 
 we discuss why the solutions to the two-dimensional Schroedinger equation can 
 explain the resonance states of elementary particles. Finally, we summarize 
 our findings in Section 5.\\

\section*{2. Logarithmic Plot of the Excited States of Charmonium and
Bottomonium }

In 1968, the author of the referenced paper proposed that the resonance
levels could be explained using a logarithmic potential {[}1{]}. The
logarithmic model gained attention as a potential {[}2{]} to describe
the interaction between quarks and antiquarks following the discovery of
bottomonium by the Columbia-FNAL-Stony Brook collaboration in 1977
{[}3{]}. Accordingly, when the potential between a quark and an
antiquark is a logarithmic potential, the mass difference ($\Delta$mass)
between the excited states of bottomonium and charmonium can be
naturally explained {[}4{]}. In this chapter, we demonstrate once again
that the excited states formed by charm and bottom quarks and their
antiparticles can be represented by straight lines with extremely high
precision on a semi-logarithmic plot.\\

For the four \emph{J}\textsuperscript{PC}=1\textsuperscript{- -} 
bottomonium states,
the correlation coefficient \emph{R} is 0.99997 (four nines). In Table
1, the correlation coefficients \emph{R} for charmonium and the
resonance levels formed by light quarks and antiquarks are listed. 
The correlation coefficients \emph{R} are presented 
for the \emph{N}*(1/2)
excitation levels, which consist of three quarks (\emph{uud)}, and for
the $\Omega^{-}$ (3/2) (\emph{sss}). The slopes for each
series are also listed in this table. Furthermore, the results presented
in Figure 1 demonstrate that when the masses of the excited states of
charmonium and bottomonium are plotted on the vertical axis and the
excitation level (\emph{n}) on the horizontal axis, the excited states
form a clean straight line on a semi-logarithmic graph.\\

The results presented in Table 1 demonstrate that, among the excited
states composed of quarks of different masses, for the resonance states
$\rho$-$a_{2}$-$\rho_{3}$-$a_{4}$---which are
composed of the light \emph{u} and \emph{d} quarks---adding 1 to the
angular momentum ($\ell$+1) when plotting yields a higher correlation
coefficient [5][6]. 
However, for the other series, plotting directly starting
from \emph{n} yields a better correlation coefficient, where \emph{n}
can be regarded as the principal quantum number. This issue will be
discussed in a subsequent section, in addition to an explanation of why
the slopes are nearly identical. \\

\begin{figure}[t]
\hspace{10mm}
\vspace{-15mm}
\includegraphics[keepaspectratio, width=19cm]{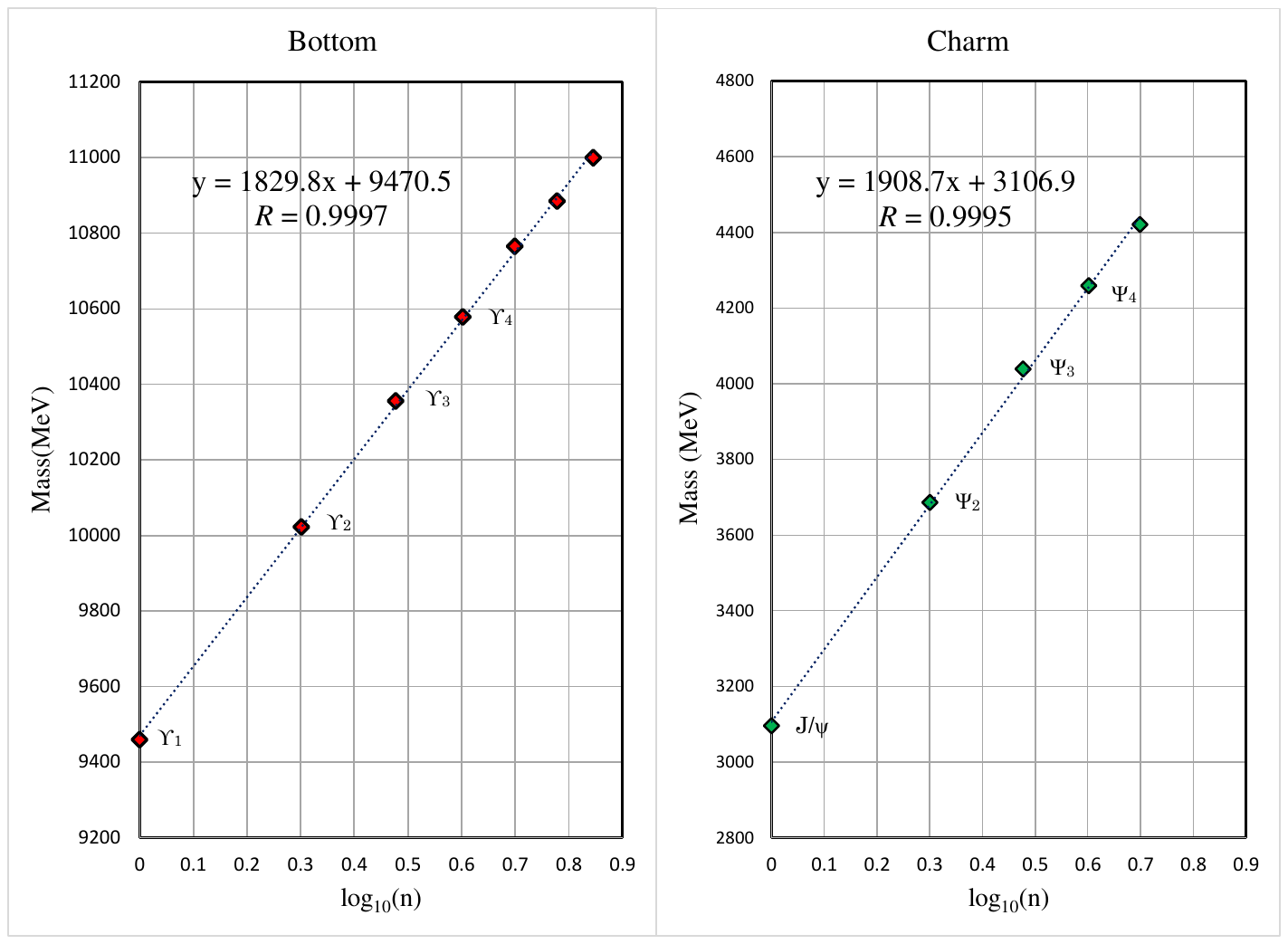}
\caption{The experimental mass data of bottomonium (left) and
charmonium (right) are plotted on a semi-logarithmic plot. The
correlation coefficients \emph{R} between the data points and the linear
line are 0.9997 and 0.9995, respectively. On the bottomonium plot, we
include three higher states of bottomonium recently observed in the
Belle II experiment with rather wide spreads {[}7{]}. However, when we
employ the four experimental points, the correlation coefficient
$R$ is ultimately 0.99997. Here, $\Upsilon_{1}$ to
$\Upsilon_{4}$ correspond to $\Upsilon$(1S) to 
$\Upsilon$(4S) states, respectively.}
\label{fig:01}
\end{figure}



:
\begin{tabular}{|l|l|l|l||l|l|}

 \hline
           
 Series                   & R         & R            & data    & quark mass & sope and intercep             \\
       (type of quark)  &  from n  &  from n+1 & point   &                &  Mass  (MeV/$c^{2}$)        \\
 
 \hline 
Bottomonium ($\Upsilon$)(b) & 0.99997 & 0.9952 & 4(*) & 4.18 GeV & 1829.8 $\cdot$log(n)+9470.5\\

 \hline 
Charmonium (J/$\psi$)(c) & 0.9995 & 0.9952 &  5  &  1.27 GeV & 1908.7 $\cdot$log(n)+3106.5\\    
 \hline 

$\rho$-a2-$\rho$3-a4 (u,d) & 0.9987 & 0.9999 &  4  &  2.2,4.7MeV  & 1975$\cdot$log(n)+757\\  
  \hline 

$N^{*}$(1/2) (u, d) & 0.9990 & 0.9955 &  6  &  2.2, 4.7 MeV & 1614$\cdot$log(n)+ 941.4\\    
  \hline 

$\Omega^{-}$(1/2) (s)   &   0.9992 & 0.9951 &  5  &  93 MeV   & 1189$\cdot$log(n)+ 1668\\   
\hline

\end{tabular}\\

\textbf{Table 1}. From left to right, the columns correspond to the
types of quarks constituting the resonance state, the correlation
coefficient \emph{R} when plotted starting from principal quantum number
\emph{n}=1, the correlation coefficient \emph{R} when plotted starting
from \emph{n}+1, the number of excited states used for plotting, the
estimated masses of the constituent quarks, and the slope and intercept
of the line when plotted on a semi-logarithmic graph (units:
MeV/c\textsuperscript{2}). (*) For bottomonium, when we plot four sharp
resonance states, \emph{R} becomes 0.99997, while for seven points,
\emph{R} becomes 0.9997.\\

\section*{3. Solutions of the Schr$\ddot{o}$dinger Equation in a Two-Dimensional Space}

The Schr$\ddot{o}$dinger equation in a two-dimensional space was proposed by
Atabech, Deutsch, and Lavaud in 1974 [8]\\

{
$d^{2}$($\psi$)/d$r^{2}$ + [$\lambda$ - V(r)]$\psi$ = 0.............(1) ,


where \emph{V}(\emph{r}) = \emph{q}\textsuperscript{2}ln \emph{r} and
\emph{$\psi$}(\emph{r,} \emph{$\theta$}) = f(\emph{r})·g(\emph{$\theta$}). \\

This substitution leads to

g''(\emph{$\theta$} ) = -\emph{m}\textsuperscript{2}g(\emph{$\theta$} ), g(\emph{$\theta$}) =
sin \emph{m$\theta$} or cos \emph{m$\theta$}........ (2)\\

and\\

\emph{f}''(\emph{r}) + \emph{f}'(\emph{r})/\emph{r} + \{$\lambda$ -- V(\emph{r})
-- \emph{m}\textsuperscript{2}/\emph{r}\textsuperscript{2}\}
\emph{f}(\emph{r}) = 0..........(3)\\

To solve the problem of the two-dimensional Coulomb force in condensed
matter physics, they introduced the two-dimensional Schrr$\ddot{o}$dinger equation
and solved it numerically. In this paper, we seek solutions to the
two-dimensional Schrr$\ddot{o}$dinger equation to describe the excited states of
elementary particles.\\

As we have previously published a method for deriving the eigenvalues of
the two-dimensional Schr$\ddot{o}$dinger equation in prior papers {[}9, 10{]}, we
will use only those results in this paper. The eigenvalues obtained by
solving the two-dimensional Schr$\ddot{o}$dinger equation and the
three-dimensional Schr$\ddot{o}$dinger equation are listed side by side below.
Upon comparing the two, we find that the difference between them lies in
the centrifugal force term arising from angular momentum. Therefore, in
this paper, we investigate how this difference in centrifugal force
affects the spectra of eigenvalues and compare them with actual
experimental results.\\

$\ddot{\chi}$(r) + [ $\lambda$ - V(r) - ($m^{2}$ -1/4)/$r^{2}$]$\chi$(r) = 0.....(4)\\

$\ddot{u}$ + [ E - V(r) - $\ell$($\ell$+1)/$r^{2}$] $u(r)$ = 0..... (5)\\

Equation (4) is the Schroedinger equation in a two-dimensional space,
while Equation (5) is the Schroedinger equation in the three-dimensional
world with which we are familiar. Here, we rewrite Equation (3) using a
new coordinate $f (r)$= $\chi(r)$/$\surd$r, yielding Equation
(4). Comparing the two, we find that the only difference can be found in
the centrifugal force term. Specifically, the difference appears in the
following:\\

($m^{2}$ - 1/4)/$r^{2}$ $\longleftrightarrow$ $\ell$($\ell$ + 1)/$r^2$,....(6)\\

Here, we interpret the \emph{m} introduced by ADL as the total angular
momentum. In the two-dimensional plane, the identification between the
angular momentum ($\ell$) and spin angular momentum (s) is impossible. It may
be easier to visualize a vortex on a flat surface.\\

Therefore, in the case of bottomonium, where the total angular momentum
is 1, the centrifugal force term is 0.75 in the two-dimensional model
and 0 in the three-dimensional model, resulting in a pure logarithmic
potential. In the two-dimensional model, the centrifugal force term can
be neglected---that is, the potential takes the form of a pure
V(\emph{r}) $\sim$ log($r$/$r_{o}$)---
only when m = 1/2. 
Keeping these differences in mind, we solved 
the Schrr$\ddot{o}$dinger equation using the
Numerov method {[}11, 12{]}, with the results shown below. In fact, when
solving the Schr$\ddot{o}$dinger equation numerically, we used the potential
V(r) = 8$\times$$log_{10}$(\emph{r}) and obtained the
solution. One of the potentials,V (r) =
-5.0+8$\times$$log_{10}$(r), is depicted in Appendix Figure
A5. We therefore solved the following differential equation:\\

$\ddot{u}$(r) + [E -- 8$\times$$log_{10}$(r) -
($m^{2}$-1/4)/$r^{2}$] u(r) = 0 , ..........(7)\\

The radial density (\emph{r}\textbar{}\emph{uu}*\textbar) of the normalized
wave function ($\int$\emph{u*u}d\emph{r}=1) is plotted in Figure 2.
Probability densities in $\chi$-space are presented in Appendix Figure A6.
They correspond to the bottomonium and charmonium with \emph{m}=1, as
the principal quantum number increases in increments of one, multiplied
by \emph{r}.\\

Figure 3 represents the behavior of the most probable radius
\emph{r}\textbar{}\emph{uu}*\textbar{}
when the nodal quantum number $n_{r}$ remains constant at 0
and only the angular momentum $\ell$ increases.
Readers may notice an interesting trend: The peak distance of radial density
increases in proportion to the angular momentum \emph{$\ell$}. The
correlation coefficient \emph{R} with a straight line is 0.999999,
indicating an excellent fit. The $\chi^{2}$ is only 0.00428.
The reason for this relationship will be discussed
in a subsequent section.

We have also presented the
eigenvalues as graphs in Appendix Figure A7. For the two-dimensional
equation, we increased \emph{m} in increments of one, and for the
three-dimensional case, we also increased $\ell$ in increments of one. In
this analysis, we assumed that V(\emph{r)} takes the same form and
calculated the eigenvalues \emph{E}. 

Our analysis revealed that when
plotting on a logarithmic graph, starting the plot at n = 2 provides a
better fit to the data than starting at n = 1. This finding is
consistent with the results of the plot for
$\rho$-$a_{2}$-$\rho_{3}$-$a_{4}$ series
for the three dimsnsional case.

The solutions to the
two-dimensional Schr$\ddot{o}$dinger equation exhibit the same trend, suggesting
that the effect of centrifugal force is significant, making it
impossible to represent the eigenstates using a pure simple logarithmic
plot as in the case of the
$\rho$-$a_{2}$-$\rho_{3}$-$a_{4}$ resonance
series. In other words, the relation \emph{n} =
$n_{r}$ + $\ell$ +1 still holds in the two-dimensional
case. Therefore, when $\ell$=0, n is given by n=$n_{r}$+ 1
and $n_{r}$ =0,1,2,3,....
\\

\begin{figure}[t]
\hspace{15mm}
\vspace{-5mm}
\includegraphics[keepaspectratio, width=15cm]{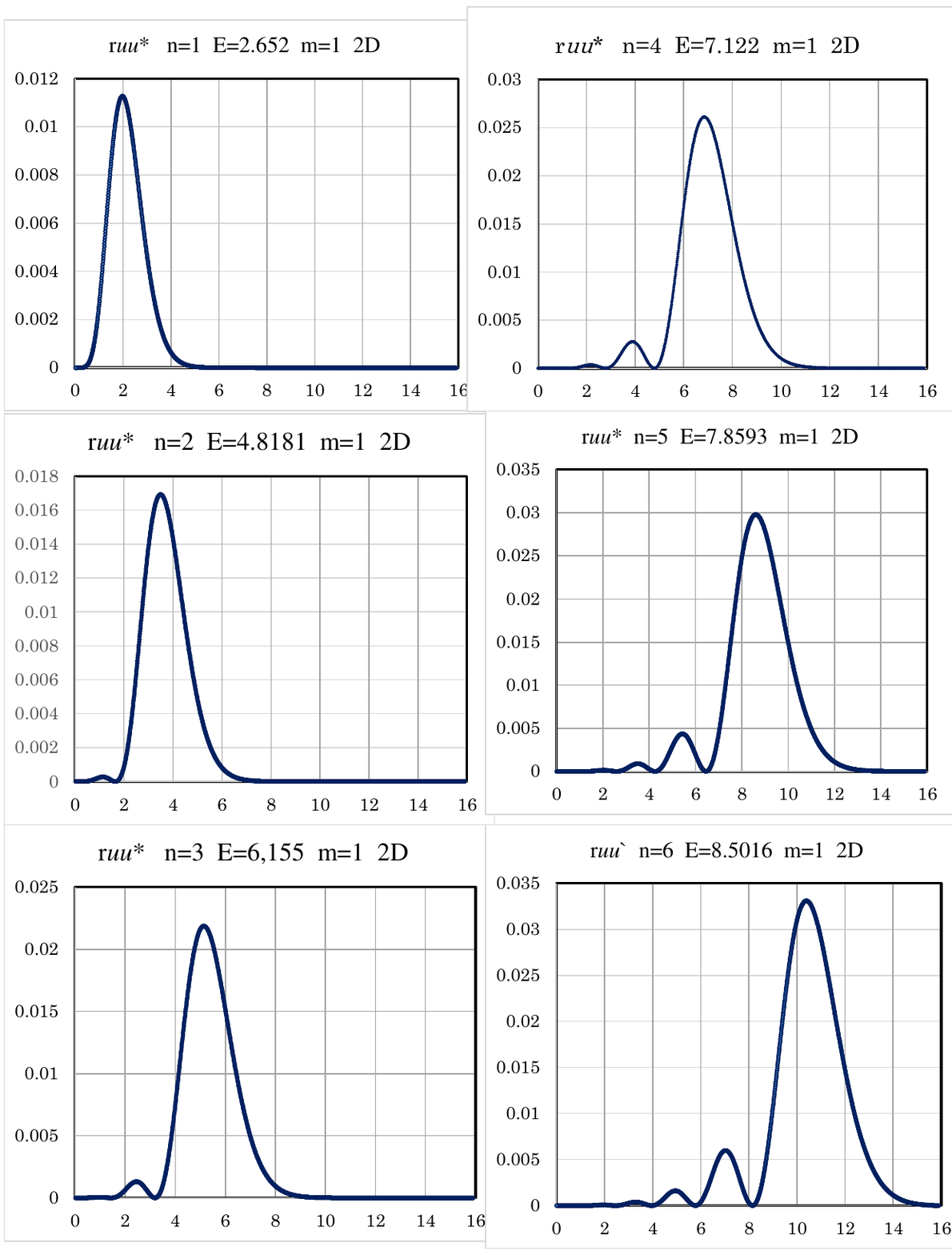}
\caption{.The radial density distribution
\emph{r}\textbar{}\emph{uu}*\textbar{} in \emph{$\chi$}-space or radial
distribution function in f-space of
the two-dimensional Schr$\ddot{o}$dinger equation for the principal quantum
number (\emph{n}) changing from
\emph{n}=1 to 6 under \emph{m}=1. The vertical axis represents the
normalized probability amplitude within
d\emph{r}=0.01 multiplied by the distance \emph{r} from the origin,
while the horizontal axis presents the distance
from the origin. The wave function (\emph{u}) has been derived
numerically under the potential 
V(r) = - Vo+ 8$\times$$log_{10}$(r)}
\label{fig:02}
\end{figure}


\begin{figure}[t]
\hspace{10mm}
\vspace{5mm}
\includegraphics[keepaspectratio, width=14cm]{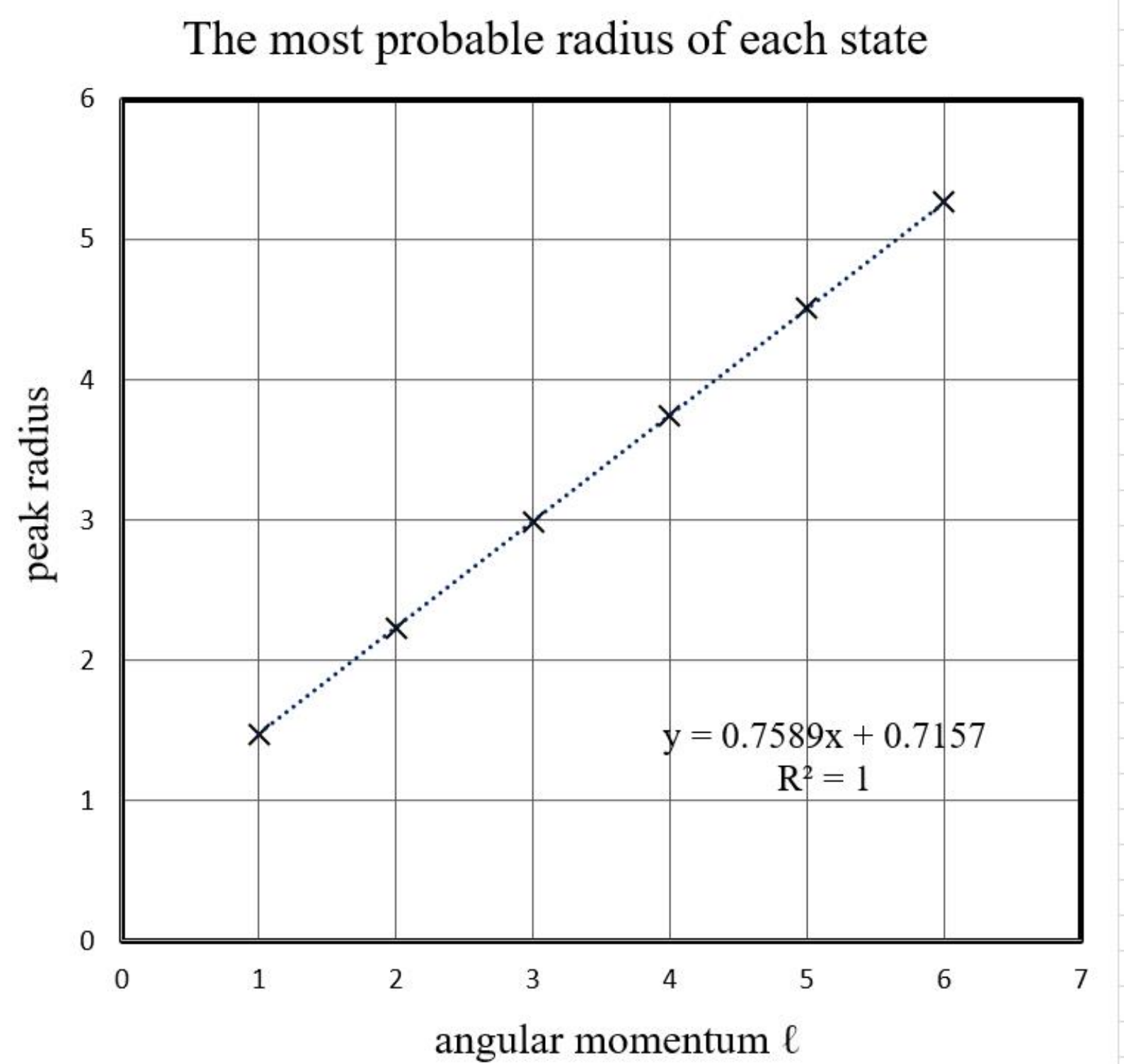}
\caption{The most probable radius \emph{r}\textbar{}\emph{uu}*\textbar{}   
predicted by the two-dimensional Schr$\ddot{o}$dinger equation is plotted for the angular momentum ($\ell$) from $\ell$=1 to 6. The peak radius of the density distribution may be fit by the line with a correlation coefficient $R$= 0.999999(six nines). 
The$\chi^{2}$ is 0.00428.}
\label{fig:03}
\end{figure}

\section*{4. Discussions}
In this section, we will examine why the resonant levels of mesons are
expressed by a logarithmic potential. We will also consider why the
radial densities \emph{r}\textbar{}\emph{uu}*\textbar{} are proportional
to the angular momentum $\ell$.\\

\textbf{4.1} \emph{Electric field induced by the Electric Dipole}\\

According to Gauss's theorem, the electric field generated by a charge
placed on a two-dimensional plane is described by \textbf{F}(\emph{r})
$\sim$ 1\emph{/r}. Therefore, the potential energy is
described by V(\emph{r}) $\sim$
log($r$/$r_{o}$). Furthermore, it is known from
the virial theorem that in a force where \textbf{F}(\emph{r})
$\sim$1/\emph{r}, the kinetic energy remains constant
{[}13{]}. Although the logarithmic potential is an attractive concept,
it would be difficult to believe that hadron resonance states occur in two
dimensions. Therefore, in this section, we will first illustrate the
electric field generated by an electric dipole field in a diagram to
understand the two-dimensional dipole field and then attempt to apply
this understanding to the gluon field.\\

Consider a case where two charges \emph{q} are placed at a distance
2\emph{d} apart. Let us consider a combination of charges with the
distance 2\emph{d}, which forms a dipole state: (-\emph{q}, -\emph{q}).
Furthermore, for each combination, by changing the distance \emph{d},
let us visualize the electric fields generated by each charge using
contour lines in a two-dimensional plane in Figure 4.\\

In Appendix Figure A8, we also illustrate standard three-dimensional diagrams of
the electric fields generated by the two charges (-\emph{q}, -\emph{q})
in the three-dimensional space. In comparison, Figure 4 illustrates the
electric fields generated by the two charges of -\emph{q} separated by a
distance of \emph{d=}20 in a two-dimensional plane. Here, the parameters
have been adjusted so that the electric field follows
\textbf{F}$\sim$1/\emph{r}\textsuperscript{2} in
three-dimensional space and \textbf{F}$\sim$1/\emph{r} in
two-dimensional space.\\

\begin{figure}[t]
\hspace{1mm}
\vspace{5mm}
\includegraphics[keepaspectratio, width=17cm]{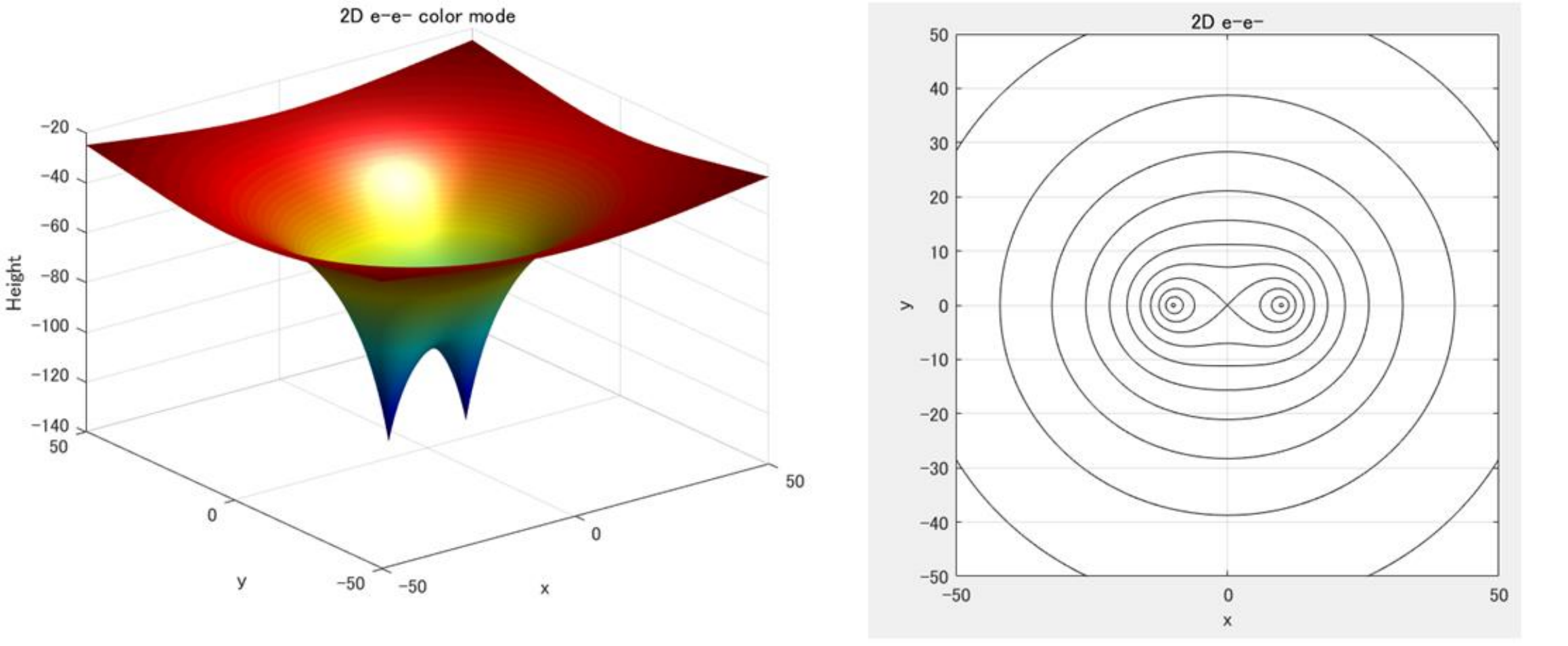}
\caption{The electric fild (photon density) distribution, induced by the
electric dipole, on the two-dimensional plane (on the x-y plane) is
shown for the case of the dipole distance of \emph{d}=20. The density
distribution is shown by the contour lines. The lines are drawn at
intervals of 10 in height, with the peak value set to 100. The electric
field distribution is assumed to follow \textbf{E}(\emph{r})
$\sim$1/\emph{r.} It would be interesting to compare this
representation with the gluon distribution in $q$$\bar{q}$ space.}
\label{fig:04}
\end{figure}

\textbf{4.2} \emph{An} \emph{application of the electric dipole field
model to the gluon field}\\

In this section, it is necessary to explain why Figure 4 is applicable
to the gluon field emitted by a quark. The electric field generated by a
charge \emph{q} in classical electromagnetism can be interpreted as
the photon density distribution from
the perspective of elementary particles as follows.\\

A charge \emph{q} is associated with an energy fluctuation of $\Delta$E
over a short time interval $\Delta$t
The well-known uncertainty
relation ($\Delta$E$\cdot\Delta$t $\sim$ $\hbar$) holds between the two. 
If, during the time interval $\Delta$\emph{t}, there is no charge on the other side to receive
this photon, the virtual photon returns to the original charge \emph{q}.
As a result of the repetition of this process, the electric field
\textbf{F}$\sim$\emph{q}\textsuperscript{2}/\emph{r}\textsuperscript{2} 
in classical
electromagnetism may be formed. We conjecture that 
the same process also operates in the
``strong force'' between quarks mediated by gluons. Figure 4 was created
by taking into account the electric field in a two-dimensional space,
\textbf{F}$\sim$\emph{q}\textsuperscript{2}/\emph{r}. In
other words, could Figure 4 be compared with the distribution of gluons
emitted by quarks? For this reason, we illustrate a two-dimensional
dipole electric field in Figure 4.\\

\textbf{4.3} \emph{Semi-classical Approach under the Logarithmic
Potential}\\

Let us consider why the relationship shown in Figure 3 holds. To
understand this intuitively, we consider the problem within the
framework of semi-classical quantum theory. Suppose the force acting
between a quark and an antiquark is described by F(\emph{r}) =
$\mathcal{G}$/$r$. Then, the potential energy can be written as V(r) =
$\mathcal{G}$$\cdot$log(r/$r_{o}$). 
Here, $r_{o}$ is
the de Broglie wavelength. Since we are considering meson systems, the
reduced mass \emph{$\mu$} is half the mass of the quarks constituting the
resonance states. Furthermore, the coupling constant $\mathcal{G}$ is a function of
the strong interaction coupling constant $\alpha_{s}$\\

If the two-dimensional angular momentum $\ell$ is quantized according to
semi-classical theory, the relationship $\ell$ = $\mu$\emph{v·r} = n$\hbar$ holds. As
the two-dimensional centrifugal force $\mu$v\textsuperscript{2}/\emph{r} and
the centripetal force $\mathcal{G}$/\emph{r} balance each other, we obtain Equation
(8).\\

$\mu$$v^{2}$/r = $\mathcal{G}$/r and $\mathcal{G}$ =
$\mu$\emph{v}\textsuperscript{2} ....(8)\\

$\ell$ = $\mu$\emph{vr} = n$\hbar$, \emph{r} = n·($\hbar$/$\mu$\emph{v}).... (9)\\

Equation (8) suggests that motion under the logarithmic potential
involves constant kinetic energy. This behavior is consistent with the
virial theorem. It is known that the virial theorem also holds in the
quantum mechanical world {[}13{]}.\\

Figure 3 presents the results obtained when the angular momentum $\ell$
 is increased in increments of one under \emph{$n_{r}$} = 0.
 If we define the orbital
radius \emph{r} for the case $\ell$ = 1 as $r_{o}$, then
the $\ell$-th \emph{r} corresponds to a position that is an integer multiple
of the de Broglie wavelength $r_{o}$,
\textless{}\emph{r}($\ell$)\textgreater{} =$\ell$ $r_{o}$. In
other words, this relationship suggests that the peak value of the
radial density is a multiple of $r_{o}$. Figure 3
reflects this fact. Furthermore, the energy level
$E_{n}$ of the $\ell$-th excited state of a quark and an
antiquark can be written as follows, given that\\

  \emph{E} = \emph{T} +\emph{V} and 
  \emph{V}(\emph{r}) = -\emph{V}o + $\mathcal{G}$$\cdot$log(r/$r_{o}$):\\

$E_{n}$ = 1/2$\mu$$v^{2}$ - $V_{o}$ + $\mathcal{G}$$\cdot$log($\ell$) 
= 1/2$\cdot$$\mathcal{G}$ - $V_{o}$ + $\mathcal{G}$$\cdot$log($\ell$)                             ......(10)\\

 Equation (9) suggests that it may hold not only
  for the angular momentum but also
for variations in the principal quantum number.
We believe this relationship can extend to the excited levels of
charmonium and bottomonium. 
They can be represented by nearly straight lines
as shwon in Appendix Figure A9. 
However, this equation cannot explain why
the value of the slope $\mathcal{G}$ holds not only for charmonium and bottomonium
but also for the resonance levels of
$\rho$-$a_{2}$-$\rho_{3}$-$a_{4}$, which are
composed of light quarks.\\

One possible explanation is that the strong interaction is a short-range
force. That is, the strong interaction is determined by the well-known
distance of 1.3 $\times$ 10\textsuperscript{-13} cm, the inverse of the pion
mass; at that distance, pions are virtually emitted and absorbed. It may
be reasonable to assume that quark resonance occurs when a system
consisting of a quark and an antiquark forms at a de Broglie wavelength
that exactly matches the interaction radius and its area of
$\sigma$\textasciitilde40mb.\\

\section*{5. Summary}

In this paper, we examine why experimental data show that the excited
states of charmonium and bottomonium---composed of heavy charm and
bottom quarks, respectively---can be represented by nearly straight
lines on a semi-logarithmic graph as an excellent approximation.
Incidentally, the correlation coefficient \emph{R} for the four excited
states of bottomonium ($\Upsilon$(1S), $\Upsilon$(2S),
 $\Upsilon$(3S), and $\Upsilon$(4S)) on a
semi-logarithmic graph was 0.99997. This example may provide a clue to
the origin of the straight lines on the semi-logarithmic plot.\\

Numerical solutions to the Schr$\ddot{o}$dinger equation for the
three-dimensional logarithmic potential have been provided in previous
studies {[}14, 15, 16{]}. However, as there are no examples of solving
the two-dimensional Schr$\ddot{o}$dinger equation to describe the motion under
the logarithmic potential, the authors solved it using the Numerov
method and determined the eigenvalues. 

The primary conditions under
which the solution was obtained were aligned with eigenvalues:
two-dimensional angular momentum $m$ was fixed at $m$ = 1,
and the nodal quantum number ($n_{r}$) was increased in
increments of one. 
Figure A9 presents the results of the numerical calculations 
with $R$$\sim$ 0.9996.
The value is consistent with the correlation coefficientt $R$ with 
the observed results shown in Figure 1 as 0.9997 for the bottomonium.

It was also demonstrated that the six obtained eigenvalues
could be represented by a straight line on a semi-logarithmic graph with
a correlation coefficient of 0.9981and 0.9998 (Figure A7; 
for $n_{r}$=0 and $m$ increases 
from 1 to 6). Furthermore, it was found that
the peak value of the radial density
\emph{r}\textbar{}\emph{uu}*\textbar{} could also be represented by a
straight line expected from semi-classical theory with a correlation
coefficient \emph{R} $\sim$ 0.999999 (Figure 3). Based on the
above results, it is believed that the quark--antiquark resonance states
are realized in a state close to the two-dimensional x-y plane.\\

In this paper, we conjecture that, based on observed experimental data,
it could be considered that the interaction between quarks and
antiquarks occurs in a two-dimensional space via gluons; however, we
have not yet proven that it occurs in a two-dimensional space.\\

We predict that a solution to resolve it will be obtained if the spin-0
particle $\eta_{c}$(3S), formed by charm quarks, is
experimentally confirmed. In the three-dimensional space, extending the
logarithmic plot predicts that the $\eta_{c}$(3S) state
lies at 4019.8 MeV. While an excited state does indeed exist at
4024.1MeV, its isospin is 1, not 0, as would be expected from the
$\eta_{c}$(3S) state. In comparison, in the
two-dimensional case, the solution of the Schr$\ddot{o}$dinger equation predicts
3955MeV {[}7{]}. An enhancement has already been observed in this region
as well; however, its details remain unclear due to the small number of
events around 3950 MeV in Figure 3 of the paper reporting the
experimental data [17].  \\

\textbf{Funding:} This work was performed using the facilities of the
Institute for Space-Earth Environment Research (ISEE), Nagoya
University.\\

\textbf{Data Availability Statement:} All data we used are based on the
data published by the Particle Data Group. We thank the PDG group.\\

\textbf{Acknowledgments:} The author acknowledges Dr. Yoshiki Teramoto
of Osaka Public University for the very valuable comments given on the
draft of the manuscript. The author thanks Dr. Shoichi Shibata of
Chubu University for his many helpful comments during the editing of
this paper.\\

\section*{References}

1. Muraki, Y., A new mass formula of elementary particles, Progr. Theor. Phys., 1969, 41, 473-478. DOI: https://doi.org/10.1143/PTP.41.473.

2. Jackson, J. D., Quigg, C., and Rosner, L. L. New Particles, Theoretical, Proceeding of the 19th International Conference on High Energy Physics (Tokyo) 1978 B8. (ICHEP78) CERN Document Server p391, New Particles, Theoretical by D, Jakson.
https://cds.cern.ch/record/870666/files/c78-08-23-p391.pdf

3. Herb, S. W., et al., Observation of a Dimuon Resonance at 9.5 GeV in 400-GeV Proton-Nucleus Collision. Phys. Rev. Lett., 1977, 39, 252-255.
  DOI: https://doi.org/10.1103/PhysRevLett.39.252
  
4. Quigg, C and Rosner, J. L., Quarkonium Level Spacings, Physics Letters, 1977, B71, 153-157. DOI: 10.1016/0370-2693(77)90765-1

5. Y. Muraki, K. Mori, and M. Nakagawa, Logarithmic mass formulae for elementary particles and a new quantum number, Nuovo Cimento Letters 23 (1978) 27.

6. Jean-Marc Richard, An introduction to the quark model, arXiv:1206.4326v2,
https://doi/org/10.48550/arxiv.1205.4326

7. The Belle II Collaboration, Adachi et al., Study of $\Upsilon$(10753) decays to $\pi^{+}$$\pi^{-}$$\Upsilon$(nS) final states at Belle II, 
J. High Energy Phys. 2024,7,116.
    https://doi.org/10.1007/JHEP07(2024)116
    
8. Atabek, O., Deutsch, C., and Levaud, M., Schr$\ddot{o}$dinger equation for the two-dimensional Coulomb potential. Physical Review 1974, A9, 2617-2624.   DOI: https://doi.org/10.1103/PhysRevA.9.2617

9. Muraki, Y. and Shibata, S., A Meson Binding-state Model in the Two-Dimensional Space, Particles 2026, 9, 55-67. https://doi.org/10,3390/particles9020055 ibid,

10. Muraki, Y. and Shibata, S., Prediction of Toponium mass using Logarithmic Potential model. Proceed. 39th ICRC in Geneva (2025), PoS(ICRC2025) 341.   
DOI: https://doi.org/10.22323/1.501.0341

11. Simons, T. E., A Numerov-type method for the numerical solution of the radial Schr$\ddot{o}$dinger equation. Applied Numerical Methods 1991, 7, 201-206.  
 DOI: https://doi.org/10.1016/0168-9274(91)90063-6

12. Vigo-Aguiar, J. and Ramos, H., A variable-step Numerov method for the numerical solution of The Schr$\ddot{o}$dinger equation. J. Math Chem 2005, 37, 255-262.  
DOI; https://doi.org/10.1007/s10910-004-1467-3

13. Bransden B. H. and Joachain C. J., Physics of Atoms and Molecules, published in 1983 by Longman Scientific and Technical, page 147-148.

14. Ciftci, H.; Ateser, E.; Koru, H. The power-law and the logarithmic potentials. J. Phys.  A Math. Gen. 2003, 36, 3821–3828. 
    DOI: 10.1088/0305-4470/36/13/313
    
15. Roy, A. K. Calculation of the bound states of power-law and logarithmic potentials through a generalized pseudo spectral method. J. Phys. G Nucl. Part. Phys. 2004, 30, 269–278. DOI: 10.1088/0954-3899/30/3/003

16 Hall, Richard L. and Katatbeh, Qutaibeh D., Semiclassical energy formulas for power-law and log potentials in quantum mechanics, 
	    J. of Phys. A. Math. Gen. 2003 36, 7173. DOI:10.1088/0305-4470/36/25/317

17. The Belle collaboration, Observation of a Charmonium-like State Produced in
association with J/$\psi$ Annihilation at $\surd$s=10.6GeV. Phys. Rev. Lett. 2007,98 082001.
DOI: https://doi.org/10.1103/PhysRevLett.98


\begin{figure}[t]
\centering
\includegraphics[keepaspectratio, width=10cm]{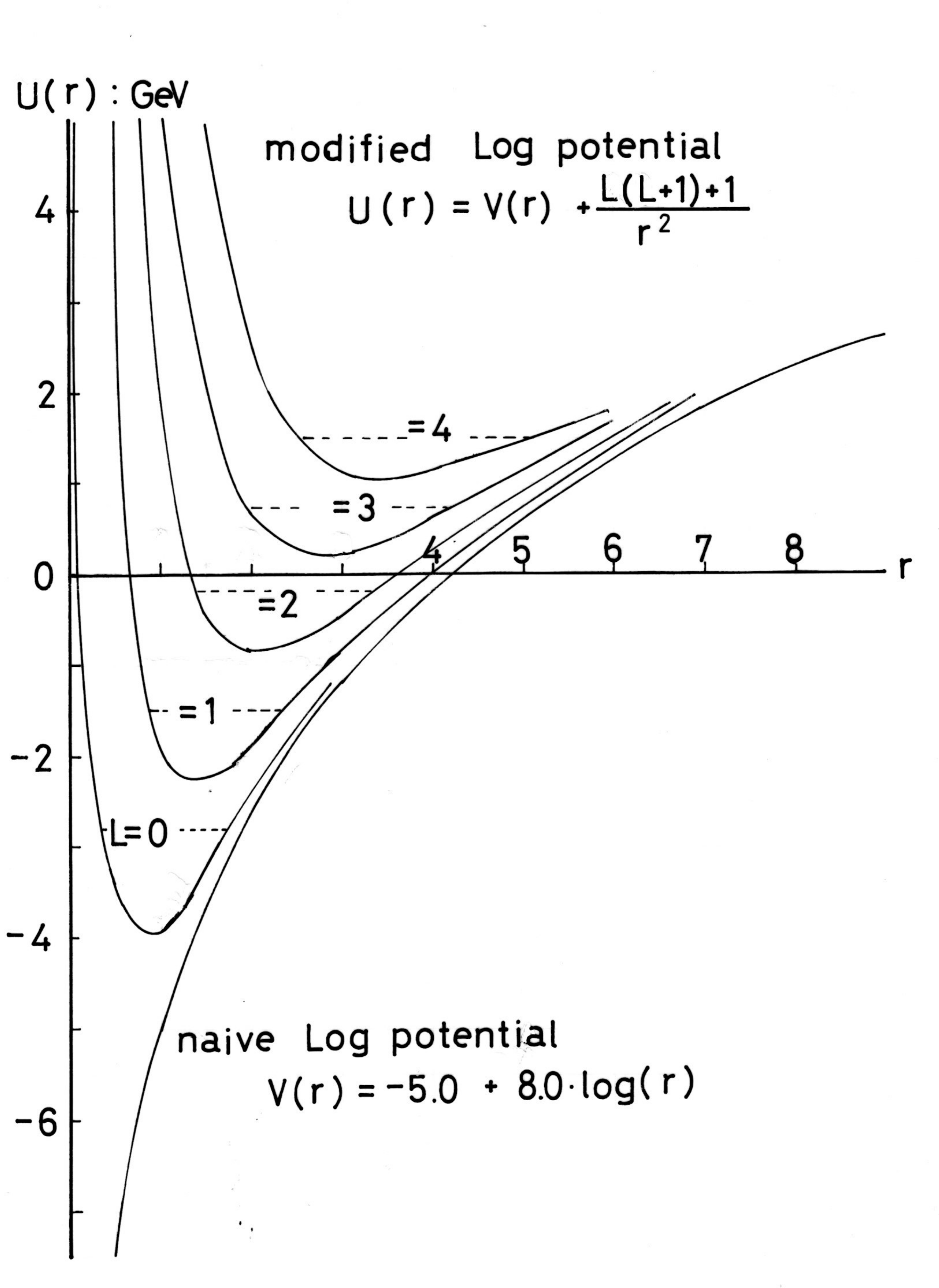}
\caption{Figure A5. Typical shape of the logarithmic potential used in the numerical calculation. The naive model V(r) = -5.0 +8.0Log(r) is used to estimate 
the eigenvalue and wave function. The modified log potential
 is also shown for various values of angular momentum in 3D space, 
from L=0 to 4. The dashed lines show the region where the kinetic energy becomes positive. The unit of $\it r$ is an arbitrary scale; however, in comparison 
with the experimental data,  r = 1 is $\sim$ 0.2 Fermi.}    
\label{fig:A5}
\end{figure}

\begin{figure}[t]
\centering
\vspace{-20mm}
\includegraphics[keepaspectratio, width=17cm]{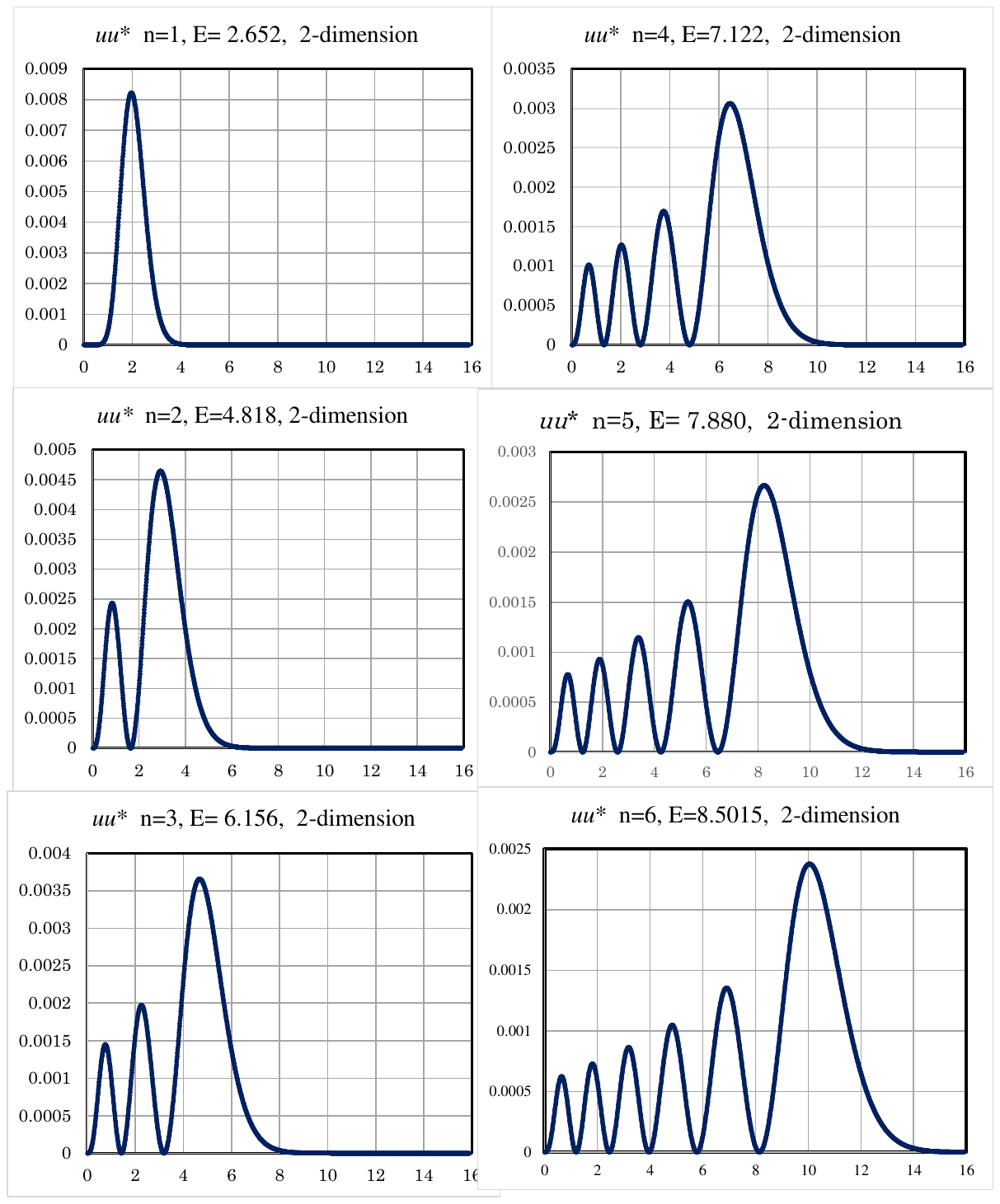}
\caption{Figure A6. The normalized probability density $\mid$uu*$\mid$
 (in $\chi$-space) is 
shown for the principal quantum numbers n=1 to 6. The vertical axis shows 
the probability of finding the object within d$r$=0.01. The wave function was 
obtained by solving the two-dimensional Schrödinger equation for angular 
momentum m=1 and the potential 
V(r) = -Vo + 8$\log_{10}$(r).}
\label{fig:06}
\end{figure}

\begin{figure}[t]
\centering
\vspace{5mm}
\includegraphics[keepaspectratio, width=17cm]{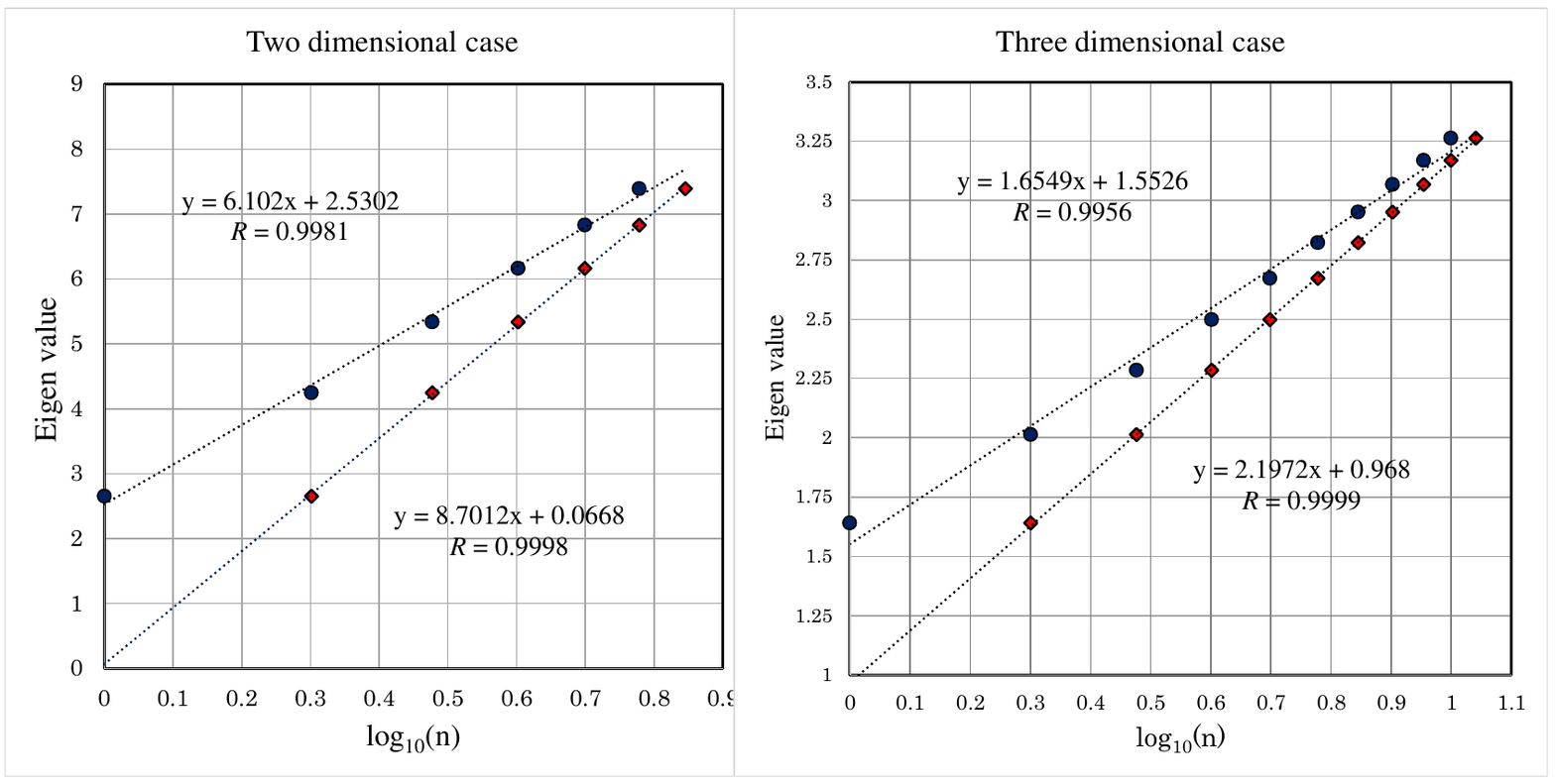}
\caption{Figure A7. The eigenvalues of the Schr$\ddot{o}$dinger equation for the two-dimensional case and three-dimensional case are shown.  The eigenvalues are plotted on the semi-logarithmic plane. The correlation coefficient $\it R$ for each process is also presented. The eigenvalues are obtained under the following conditions: (a) the total angular momentum m=1 to 6 but the nodal quantum number is fixed to $n_{r}$ = 0 (the left-hand figure for the two-dimensional case), 
and (b) the nodal quantum number is fixed to $n_{r}$=0
 but the angular momentum $\ell$ increases from $\ell$= 1 to 10 (the right-hand figure) for the three-dimensional case. The data points are taken from [15]. 
As we plot those eigenvalues from $\log_{10}$(2) (the red points), 
the correlation coefficient $\it R$ increases to 0.9998 (left) 
and 0.9999 (right), and the misfitting probability is .0004 and 0.0002, 
respectively. }
\label{fig:71}
\end{figure}

\begin{figure}[t]
\centering
\includegraphics[keepaspectratio, width=17cm]{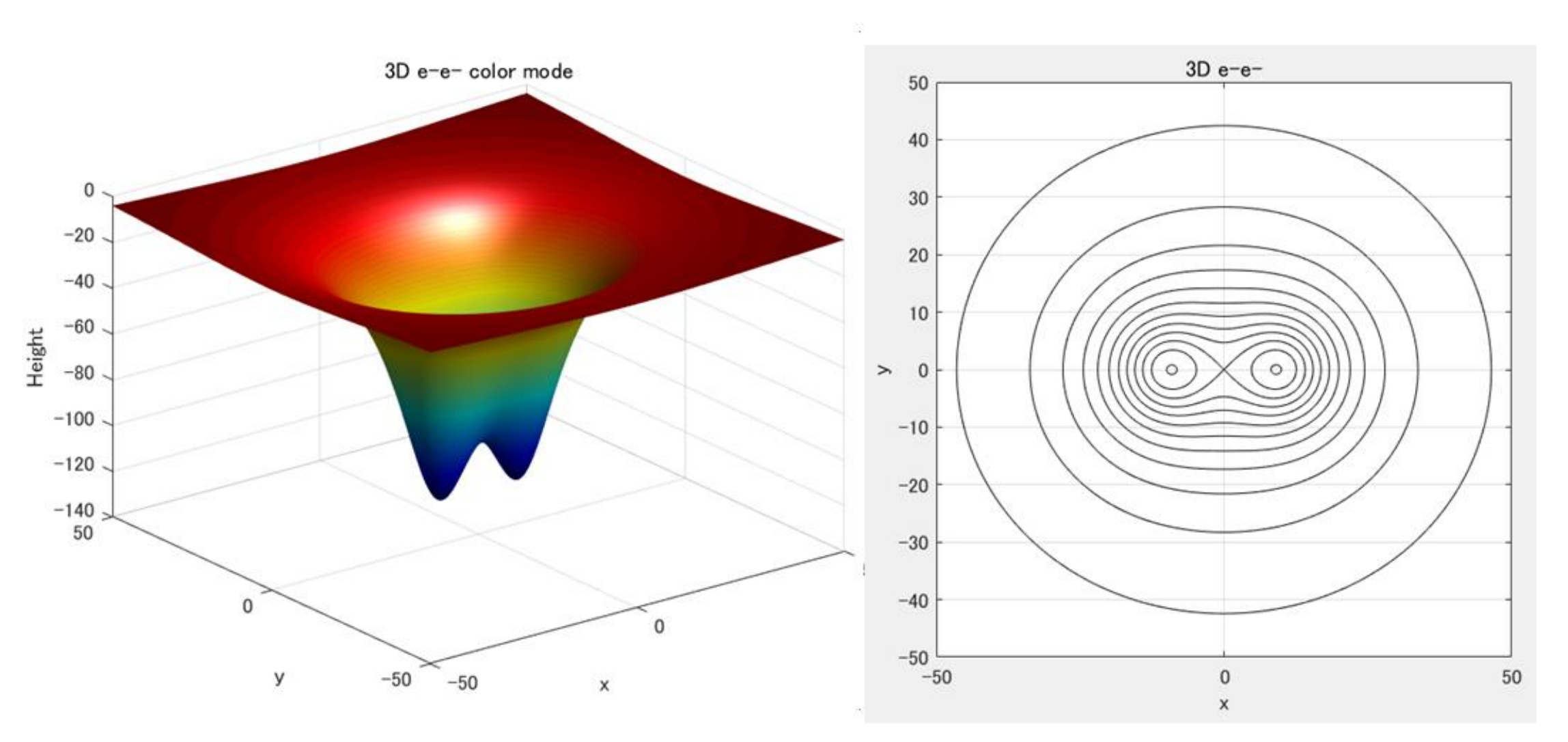}
\caption{Figure A8. The virtual photon density distribution in the three-dimensional space produced by the dipole charge (e-, e-) separated with d=20, with a maximum height of 100 at the peaks. The contour is drawn at a difference of 10 times the field strength, following F(r) $\sim$ 1/$r^{2}$.}
\label{fig:08}
\end{figure}

\begin{figure}[t]
\centering
\includegraphics[keepaspectratio, width=10cm]{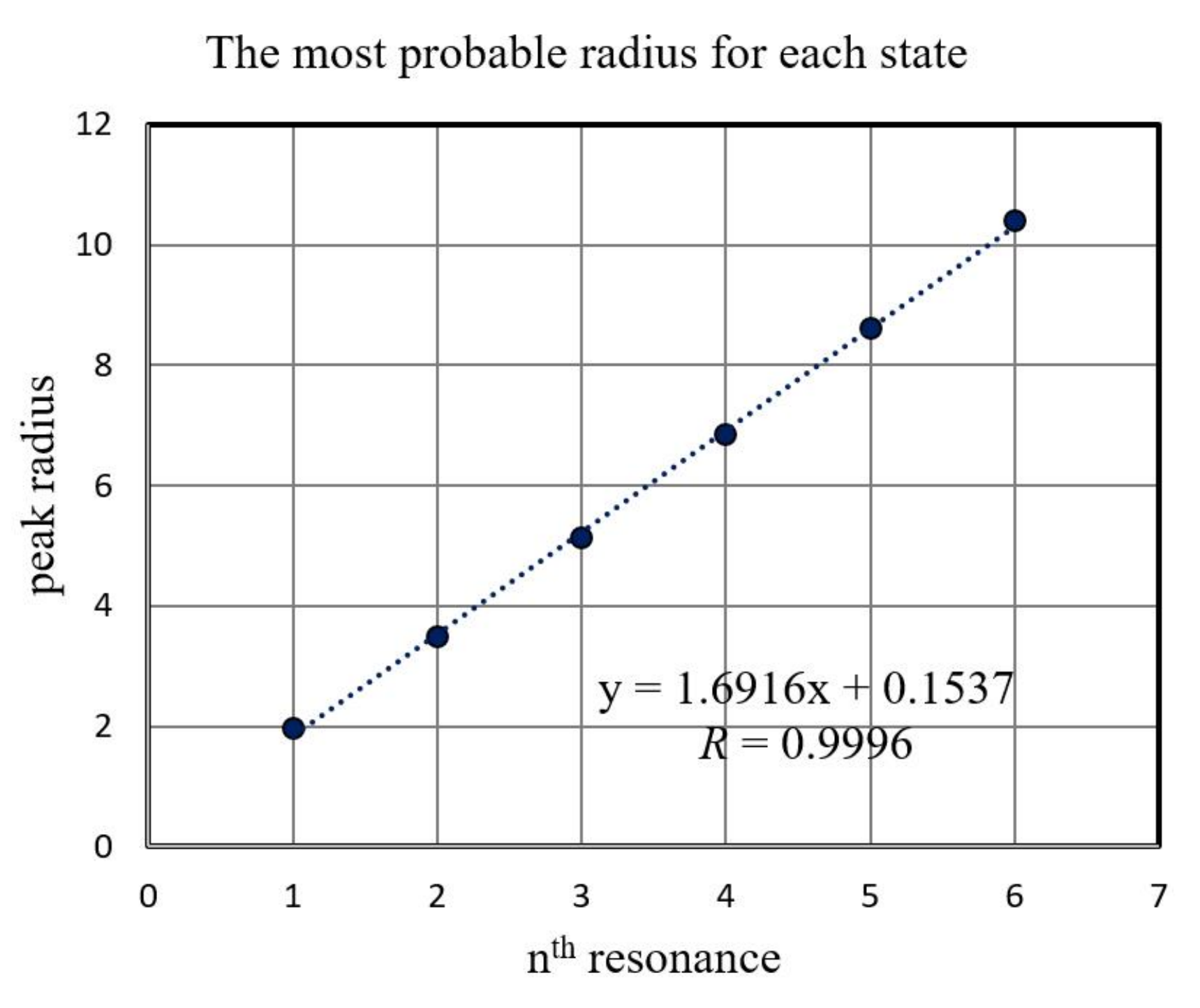}
\caption{Figure A9.
The most probable radius \emph{r}\textbar{}\emph{uu}*\textbar{}
predicted by the two dimensional Schrödinger equa-tion is plotted for the principal quantum number (n) from n=1 to 6 under $\ell$=0.  It corresponds to the charmonium and bottomonium. The peak radius of the density distribution may be fit by a straight line under the correlation coefficient R= 0.9996 or 4.05$\sigma$. The reason the correlation coef-ficient R does not approach 1.0 as shown in Figure 3 is thought to be that, in addition to the peak values far from the origin, there are several probability distributions along the line leading to the origin. In other words, this is thought to be due to the presence of the nodes.}
\label{fig:09}
\end{figure}

\end{document}